\pdfoutput=1
\documentclass[twocolumn,reprint,secnumarabic,nobibnotes,superscriptaddress,amsmath,amssymb,aps,prb,10pt,floatfix]{revtex4-2}

\usepackage{graphicx}
\usepackage{txfonts}
\usepackage{epstopdf}
\usepackage{url}
\usepackage{etoolbox}
\usepackage[colorlinks,bookmarks=true,citecolor=blue,linkcolor=blue,urlcolor=blue]{hyperref}
\makeatletter
\newcommand{\subfiglabel}[2]{%
	\begingroup
	\edef\@currentlabel{\thefigure#1}%
	\label{#2}%
	\endgroup
}
\makeatother

\begin{document}
\title{Octupole-driven anomalous Nernst terahertz emission from antiferromagnetic \texorpdfstring{Mn$\mathbf{_3}$Ga}{Mn3Ga} films}

\author{Lei Wang}
\altaffiliation{These authors contributed equally to this work.}
\affiliation{Beijing National Laboratory for Condensed Matter Physics, Institute of Physics, Chinese Academy of Sciences, Beijing 100190, China}
\affiliation{Center for Advanced Quantum Studies and Department of Physics, Beijing Normal University, Beijing 100875, China}

\author{Linxuan Song}
\altaffiliation{These authors contributed equally to this work.}
\affiliation{Beijing National Laboratory for Condensed Matter Physics, Institute of Physics, Chinese Academy of Sciences, Beijing 100190, China}
\affiliation{Institute of Quantum Materials and Devices, School of Electronics and Information Engineering, Tiangong University, Tianjin 300387, China}

\author{Aokun Zhang}
\affiliation{Beijing National Laboratory for Condensed Matter Physics, Institute of Physics, Chinese Academy of Sciences, Beijing 100190, China}
\affiliation{University of Chinese Academy of Sciences, Beijing 100190, China}

\author{Jianlin Luo}
\affiliation{Beijing National Laboratory for Condensed Matter Physics, Institute of Physics, Chinese Academy of Sciences, Beijing 100190, China}
\affiliation{University of Chinese Academy of Sciences, Beijing 100190, China}

\author{Rongyan Chen}
\email{rychen@bnu.edu.cn}
\affiliation{Center for Advanced Quantum Studies and Department of Physics, Beijing Normal University, Beijing 100875, China}

\author{Yong-Chang Lau}
\email{yongchang.lau@iphy.ac.cn}
\affiliation{Beijing National Laboratory for Condensed Matter Physics, Institute of Physics, Chinese Academy of Sciences, Beijing 100190, China}
\affiliation{University of Chinese Academy of Sciences, Beijing 100190, China}

\author{Xinbo Wang}
\email{xinbowang@iphy.ac.cn}
\affiliation{Beijing National Laboratory for Condensed Matter Physics, Institute of Physics, Chinese Academy of Sciences, Beijing 100190, China}
\affiliation{University of Chinese Academy of Sciences, Beijing 100190, China}

\begin{abstract}
Noncollinear kagome antiferromagnets host a magnetic octupole that breaks time-reversal symmetry and generates a large Berry curvature despite negligible net magnetization. Here, we demonstrate terahertz (THz) emission from single-layer epitaxial $\mathrm{Mn_3Ga}$ thin films with out-of-plane kagome planes. Pump-polarization, field-reversal, and sample-flipping symmetries identify a bulk anomalous Nernst current driven by a laser-induced longitudinal thermal gradient. At $10~\mathrm{K}$, sweeping the magnetic field parallel to the easy plane yields hysteretic switching and zero-field remanent emission, whereas a field along the hard $c$ axis produces a linear response via spin canting. Rotating the sample about the film normal induces periodic angular variations in both orthogonal THz polarizations, confirming that the radiation is controlled by the easy-plane magnetic octupole rather than net magnetization. Under an applied magnetic field, the THz emission persists up to $300~\mathrm{K}$. These results demonstrate thermomagnetic THz generation and contact-free optical readout of octupolar states in standalone antiferromagnets.
\end{abstract}

\maketitle

Antiferromagnets are promising candidates for high-density, ultrafast spintronics due to their negligible stray fields and terahertz (THz) spin dynamics~\cite{Jungwirth2016NN,Baltz2018RMP}. Among them, the hexagonal $D0_{19}$ noncollinear antiferromagnets $\mathrm{Mn_3}X$ ($X = \mathrm{Sn, Ge, Ga}$) host a $120^\circ$ antichiral triangular spin structure in the $(0001)$ kagome easy planes, characterized by a cluster magnetic octupole~\cite{Suzuki2017}. Despite a vanishingly small net magnetization, the octupolar order breaks time-reversal symmetry and generates a large Berry curvature~\cite{Chen2014PRL,Kubler2014EPL,LiuBalents2017}, giving rise to pronounced anomalous Hall~\cite{Nakatsuji2015,Nayak2016SciAdv} and Nernst~\cite{Ikhlas2017,Li2017PRL,Guo2017} effects. These properties have spurred rapid progress in electrical switching and tunnel junctions across noncollinear antiferromagnets~\cite{Tsai2020,Qin2023Nature,Chen2023Nature,OctupoleATJ2026Nature,Zhu2024Mn3Pt}.

THz emission from magnetic films provides both a probe of photoexcited spin and charge currents on sub-picosecond timescales and a route to broadband spintronic emitters~\cite{Kampfrath2013,Seifert2022APL,Geng2026CPL}. Although time-resolved measurements on $\mathrm{Mn_3Sn}$ have demonstrated ultrafast octupole dynamics and switching~\cite{Miwa2021SmallSci,Ogawa2026NM}, previous THz emission studies on $\mathrm{Mn_3}X$ have either relied on heavy-metal bilayers for spin-to-charge conversion~\cite{Zhou2019APL,Song2025AOM} or attributed room-temperature signals from single-layer $\mathrm{Mn_3Sn}$ to ultrafast demagnetization of weak uncompensated moments~\cite{Zhou2019APL} and helicity-dependent photon-drag currents~\cite{Hamara2023CP}. Whether the magnetic octupole governing dc anomalous transport can directly drive THz emission in a standalone antiferromagnet has yet to be demonstrated.

Compared with $\mathrm{Mn_3Sn}$, which enters a helical phase below about $260~\mathrm{K}$ that quenches Berry-curvature transport~\cite{Sung2018APL}, hexagonal $\mathrm{Mn_3Ga}$ orders below $T_{\mathrm{N}} \approx 470~\mathrm{K}$~\cite{Kren1970,Liu2017} and can retain its antichiral octupolar order down to cryogenic temperatures~\cite{Song2024AFM,Raju2024PRM}. Moreover, epitaxial growth stabilizes $\mathrm{Mn_3Ga}$ films with the $(0001)$ kagome planes normal to the substrate~\cite{Raju2024PRM}. In contrast to $c$-axis-oriented films, the out-of-plane kagome orientation provides a perpendicular octupole component favorable for Hall readout and spin-torque devices~\cite{Higo2022Nature}. It also yields strong in-plane uniaxial anisotropy between the easy plane and the hard $c$ axis, allowing their magnetic responses to be compared directly in a single film.

Here, we investigate THz emission from standalone epitaxial $\mathrm{Mn_3Ga}$ thin films. Pump-polarization, magnetic-field, and sample-flipping measurements identify a laser-induced bulk anomalous Nernst effect (ANE) as the dominant emission mechanism. Sweeping the magnetic field along the easy plane and the hard $c$ axis separates hysteretic octupole switching with zero-field remanence from linear spin canting. Furthermore, resolving both orthogonal THz polarization components upon sample rotation shows that the emitted electric-field vector follows the easy-plane octupole, enabling contact-free readout of its orientation even at zero field.

\begin{figure*}[t]
	\centering
	\includegraphics[width=0.75\textwidth]{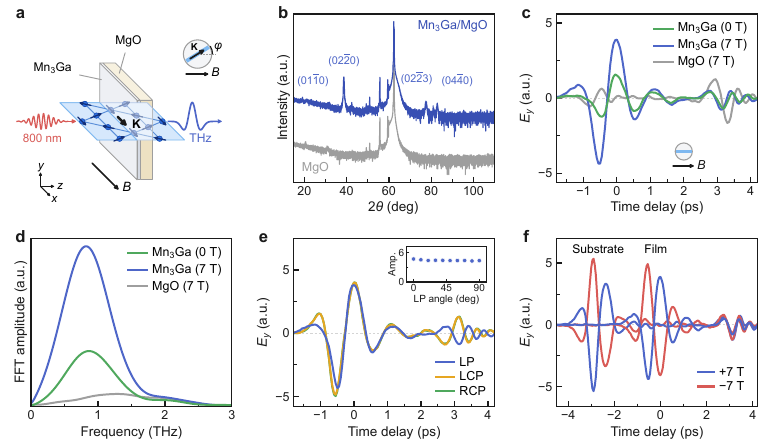}
	\caption{(a)~Schematic of the transmission-geometry THz emission setup.
		(b)~Room-temperature X-ray diffraction patterns of the $30\text{-}\mathrm{nm}$ $\mathrm{Mn_3Ga}$ film on $\mathrm{MgO}(110)$ and a bare $\mathrm{MgO}$ substrate, plotted on a logarithmic scale and shifted vertically for clarity.
		(c)~Time-domain THz waveforms $E_y$ measured at $10~\mathrm{K}$ from the $\mathrm{Mn_3Ga}$ film at $0$ and $7~\mathrm{T}$ in the easy-plane configuration, alongside a bare $\mathrm{MgO}$ substrate at $7~\mathrm{T}$.
		(d)~Corresponding Fourier amplitude spectra of the waveforms in (c).
		(e)~THz waveforms excited by linearly (LP), left-circularly (LCP), and right-circularly (RCP) polarized pump pulses at $10~\mathrm{K}$ and $7~\mathrm{T}$. The inset shows the THz peak amplitude versus the LP angle relative to the $x$ axis.
		(f)~THz waveforms at $10~\mathrm{K}$ and $\pm 7~\mathrm{T}$ under pump excitation from the film and substrate sides.}
	\label{fig:Fig1}
	\subfiglabel{a}{fig:1a}\subfiglabel{b}{fig:1b}\subfiglabel{c}{fig:1c}\subfiglabel{d}{fig:1d}\subfiglabel{e}{fig:1e}\subfiglabel{f}{fig:1f}
\end{figure*}

Time-domain THz emission spectroscopy was performed in a transmission geometry using a split-coil superconducting magnet cryostat between $10$ and $300~\mathrm{K}$ in magnetic fields up to $7~\mathrm{T}$ (Fig.~\ref{fig:1a}). Femtosecond laser pulses from a Ti:sapphire regenerative amplifier ($800~\mathrm{nm}$ central wavelength, $35~\mathrm{fs}$ pulse duration, $1~\mathrm{kHz}$ repetition rate) excited the sample at normal incidence along the $z$ axis with a fluence of $0.25~\mathrm{mJ/cm^2}$, while an external magnetic field was applied horizontally along the $x$ axis. The emitted THz transients were collected by off-axis parabolic mirrors and detected via electro-optic sampling in a $2\text{-}\mathrm{mm}$-thick $(110)$ ZnTe crystal, with a high-resistivity silicon wafer blocking the residual pump beam. Wire-grid THz polarizers selectively resolved the horizontal $E_x$ and vertical $E_y$ electric-field components. The sample was mounted on a piezoelectric rotation stage for azimuthal scans about the $z$ axis, where $\varphi$ denotes the angle between the kagome plane and the $x$ axis.

Epitaxial $\mathrm{Mn}_{3-x}\mathrm{Ga}$ thin films with a thickness of $30~\mathrm{nm}$ and $x=0.14$ (hereafter denoted as $\mathrm{Mn_3Ga}$) were grown on double-side-polished $\mathrm{MgO}(110)$ substrates ($0.5~\mathrm{mm}$) by ultrahigh-vacuum magnetron sputtering, with the composition determined using inductively coupled plasma spectroscopy. An \textit{in situ} $\mathrm{MgO}(2~\mathrm{nm})/\mathrm{W}(1~\mathrm{nm})$ capping bilayer was deposited for ambient protection, where the air-oxidized $\mathrm{W}$ top layer prevents moisture degradation of the insulating $\mathrm{MgO}$ layer~\cite{John11Formation}. Room-temperature X-ray diffraction confirms the hexagonal $D0_{19}$ phase with a predominant $(02\bar{2}0)$ reflection alongside the $\mathrm{MgO}$ substrate features (Fig.~\ref{fig:1b}), which indicates an out-of-plane kagome orientation with the $(0001)$ planes normal to the substrate surface~\cite{Raju2024PRM}.

We first examine the vertical THz component $E_y$ emitted from the $\mathrm{Mn_3Ga}$ film at $10~\mathrm{K}$ with the magnetic field parallel to the kagome plane. A clear THz pulse is observed at $7~\mathrm{T}$, while a finite signal persists at $0~\mathrm{T}$ due to the remanent magnetic order (Fig.~\ref{fig:1c}). Exciting a bare $\mathrm{MgO}$ substrate under identical conditions yields only a weak, field-independent background from the parasitic nonlinear response of the cryostat windows~\cite{wang2026Pt}. The window background is further attenuated by the metallic $\mathrm{Mn_3Ga}$ film, as evidenced by the suppressed reflection echo near $3~\mathrm{ps}$. The corresponding fast Fourier transform (FFT) spectrum spans $0.1\text{--}2.5~\mathrm{THz}$ (Fig.~\ref{fig:1d}), limited primarily by the electro-optic detection bandwidth. Under linear (LP), left-circular (LCP), and right-circular (RCP) pump excitations, the main pulses are nearly identical (Fig.~\ref{fig:1e}), and the peak amplitude is invariant upon rotating the LP angle from $0^\circ$ to $90^\circ$ (inset). This polarization insensitivity rules out optical rectification, the photogalvanic effect~\cite{Pettine2023LSA}, and the helicity-dependent photon-drag currents reported in $\mathrm{Mn_3Sn}$~\cite{Hamara2023CP}.

As shown in Fig.~\ref{fig:1f}, reversing the magnetic field ($\pm 7~\mathrm{T}$) inverts the THz waveform, confirming its magnetic origin, while switching the pump between the film side and the substrate side at a fixed field preserves its polarity. This invariance excludes interfacial spin-to-charge conversion from the capping layer, as flipping a magnetic/heavy-metal bilayer reverses the spin-current direction and inverts the inverse spin Hall signal~\cite{Kampfrath2013,Seifert2016}. In ultrathin single-layer films, heat transfer to the substrate produces a net thermal gradient pointing away from the substrate interface and thus inverts the THz polarity upon flipping~\cite{Feng2023,Zhang2023APR}. Since the $30\text{-}\mathrm{nm}$ thickness of $\mathrm{Mn_3Ga}$ exceeds the typical optical penetration depth of hexagonal $\mathrm{Mn_3}X$ metals at $800~\mathrm{nm}$~\cite{Matsuda2023PRL}, laser absorption produces a bulk longitudinal temperature gradient $\partial_z T(t)\,\hat{\mathbf{z}}$ fixed by the pump propagation direction regardless of sample orientation~\cite{Feng2023}.

The persistence of THz emission at $0~\mathrm{T}$ excludes the Lorentz-force-driven ordinary Nernst effect as the origin of the zero-field signal, indicating that it stems from spontaneous magnetic order. In $\mathrm{Mn_3Ga}$, because the nearly compensated $120^\circ$ spin texture carries only a tiny net magnetization~\cite{Liu2017,Song2024AFM}, magnetic-dipole radiation from ultrafast demagnetization is negligible~\cite{Beaurepaire2004,Lan2024}. Instead, the cluster magnetic octupole $\mathbf{K}$ breaks time-reversal symmetry and induces a large Berry curvature, driving a bulk ANE~\cite{Suzuki2017,Ikhlas2017,Guo2017}. The resulting transverse charge current $\mathbf{j}_c(t)$ follows
\begin{equation}\label{eq:ANE}
	\mathbf{j}_c(t) \propto \partial_z T(t)\,(\hat{\mathbf{z}} \times \mathbf{K}).
\end{equation}
The transient current radiates THz pulses ($\mathbf{E}_{\mathrm{THz}} \propto \partial\mathbf{j}_c/\partial t$) polarized orthogonal to both the temperature gradient and the magnetic octupole. Below, we verify the cross-product geometry through magnetic-field and azimuthal-angle measurements.

\begin{figure}[!tb]
	\centering
	\includegraphics[width=0.45\textwidth]{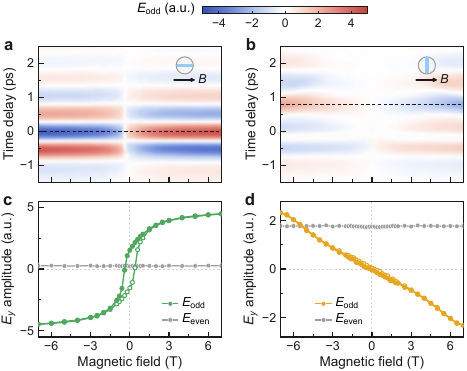}
	\caption{(a),~(b)~Color maps of the field-odd THz waveforms $E_{\mathrm{odd}}(t, B)$ for $B$ swept from $7$ to $-7~\mathrm{T}$ at $10~\mathrm{K}$ in the easy-plane and hard-axis configurations, respectively. Horizontal dashed lines mark the $E_{\mathrm{odd}}$ main peaks at $t = 0$ and $0.8~\mathrm{ps}$.
		(c),~(d)~Corresponding magnetic-field dependence of the $E_{\mathrm{odd}}$ and $E_{\mathrm{even}}$ peak amplitudes, with solid and open symbols denoting opposite field-sweep branches.}
	\label{fig:Fig2}
	\subfiglabel{a}{fig:2a}\subfiglabel{b}{fig:2b}\subfiglabel{c}{fig:2c}\subfiglabel{d}{fig:2d}
\end{figure}

To separate magnetic and nonmagnetic contributions at $10~\mathrm{K}$, we decompose the raw $E_y(t, B)$ waveforms into field-odd, $E_{\mathrm{odd}}(t, B) = [E_y(t, B) - E_y(t, -B)]/2$, and field-even, $E_{\mathrm{even}}(t, B) = [E_y(t, B) + E_y(t, -B)]/2$, components by pairing opposite field-sweep branches. When the magnetic field lies within the kagome easy plane, the entire $E_{\mathrm{odd}}$ waveform changes sign with the field (Fig.~\ref{fig:2a}). Its amplitude traces a hysteresis loop with a coercive field of about $0.4~\mathrm{T}$ and a zero-field remanence ratio of about $34\%$ (Fig.~\ref{fig:2c}), accounting for the zero-field signal in Fig.~\ref{fig:1c}. Reversing the external field drives $180^\circ$ switching of the magnetic octupole via Zeeman coupling to the weak net moment~\cite{Ikhlas2017,Song2024AFM}. Above $2~\mathrm{T}$, after the main switching completes, $E_{\mathrm{odd}}$ continues to increase gradually with field, indicating progressive alignment of residual pinned domains together with a small field-linear background.

For a field along the hard $c$ axis, $E_{\mathrm{odd}}$ exhibits a distinct waveform whose dominant peak has an opposite sign and is delayed by $0.8~\mathrm{ps}$ relative to the easy-plane response (Fig.~\ref{fig:2b}), while its amplitude scales linearly with field through the origin without hysteresis or saturation (Fig.~\ref{fig:2d}). Since strong easy-plane anisotropy confines the octupole to the kagome plane~\cite{LiuBalents2017}, a hard-axis field continuously cants the three sublattice spins toward the $c$ axis~\cite{LiuBalents2017,Li2023NC}. The resulting umbrella-like spin texture acquires a nonzero scalar spin chirality, generating a Berry curvature proportional to the applied field near the Fermi level~\cite{Li2023NC} and yielding the linear ANE emission without remanence. The delayed dominant peak suggests slower transient dynamics of the canting-induced current.

The field-even component $E_{\mathrm{even}}$ is independent of the magnetic field in both configurations, but depends strongly on the crystal orientation. When the $c$ axis lies along the $y$ detection axis, mirror symmetry across the kagome plane forbids a nonmagnetic transverse thermoelectric current, keeping $E_{\mathrm{even}}$ at the window background level. Rotating the film by $90^\circ$ aligns the kagome plane with the $y$ axis, where $E_{\mathrm{even}}$ becomes comparable to $E_{\mathrm{odd}}$ at $7~\mathrm{T}$. The crystal-locked signal likely arises from an off-diagonal Seebeck current~\cite{Yordanov2023} enabled by minority tilted grains, as indicated by the weak $(02\bar{2}3)$ peak in Fig.~\ref{fig:1b}, or by low-temperature magnetoelastic distortion~\cite{Niida1983,Song2026}.

\begin{figure}[!tb]
	\centering
	\includegraphics[width=0.45\textwidth]{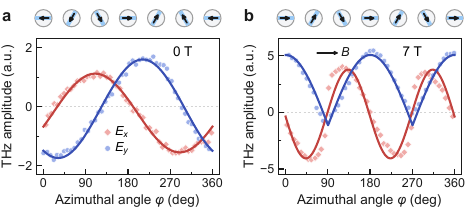}
	\caption{Horizontal and vertical THz peak amplitudes as a function of the sample azimuthal angle $\varphi$ at $10~\mathrm{K}$ under (a)~$0~\mathrm{T}$ and (b)~$7~\mathrm{T}$. Solid curves are sinusoidal fits in (a), and offset $\lvert\cos\varphi\rvert$ and $\cos 2\varphi$ reference curves in (b). The schematics at the top illustrate the in-plane octupole orientation at representative angles.}
	\label{fig:Fig3}
	\subfiglabel{a}{fig:3a}\subfiglabel{b}{fig:3b}
\end{figure}

Azimuthal-angle measurements at $10~\mathrm{K}$ further demonstrate the cross-product relation in Eq.~(\ref{eq:ANE}). As the film rotates about the $z$ axis, the easy-plane octupole reorients in the laboratory frame, and its $x$ and $y$ components drive the vertical $E_y$ and horizontal $E_x$ THz emission, respectively. At $0~\mathrm{T}$, the octupole in the remanent state rotates with the crystal and produces sinusoidal $360^\circ$-periodic variations in both THz signals with a phase difference of about $90^\circ$ (Fig.~\ref{fig:3a}). Applying a $7\text{-}\mathrm{T}$ magnetic field reduces the periodicity to $180^\circ$ (Fig.~\ref{fig:3b}). Specifically, once the kagome plane passes $\varphi = 90^\circ$ and $270^\circ$, perpendicular to the $x$-axis magnetic field, the field projection onto the easy plane points opposite to the octupole and forces it to flip by $180^\circ$, keeping its $x$ component positive (top of Fig.~\ref{fig:3b})~\cite{Ikhlas2017}. This switching rectifies $E_y$ into a $\lvert\cos\varphi\rvert$-like dependence with sharp V-shaped minima near these angles. The two observed minima differ in amplitude and deviate from zero because $E_{\mathrm{even}}$ is fixed to the crystal and changes sign along $y$ under a $180^\circ$ rotation, while the field-induced canting contribution does not. For $E_x$, each flip reverses the $y$ component of the octupole near its maximum magnitude, producing a skewed $180^\circ$-periodic variation with steeper zero-crossings at the switching angles than the $\cos 2\varphi$ reference curve.

The azimuthal modulation of both orthogonal THz channels and the large $E_x$ component parallel to the magnetic field distinguish $\mathrm{Mn_3Ga}$ from magnetization-driven emitters. In ferromagnetic films and heterostructures, whether the radiation originates from ultrafast demagnetization~\cite{Beaurepaire2004,Rouzegar2022}, the anomalous Nernst effect~\cite{Feng2023,Zhang2023APR}, or the inverse spin Hall effect~\cite{Kampfrath2013,Seifert2016}, it is polarized perpendicular to the net magnetization. Because the magnetization remains aligned with the applied field above saturation, rotating the sample yields an angle-independent output and a negligible signal parallel to the field~\cite{Kampfrath2013,Seifert2016,Feng2023}. The angular dependence in $\mathrm{Mn_3Ga}$ demonstrates that the emission stems from the easy-plane magnetic octupole rather than net magnetization, consistent with magnetotransport studies of $\mathrm{Mn_3}X$~\cite{Ikhlas2017,Li2017PRL,Song2024AFM}. The THz electric-field vector thus tracks the in-plane octupole orientation, providing contact-free readout even at zero field.

\begin{figure}[!tb]
	\centering
	\includegraphics[width=0.45\textwidth]{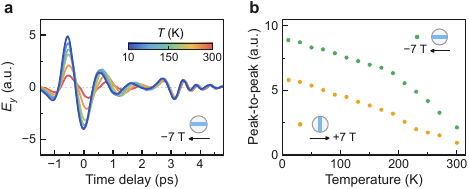}
	\caption{(a)~Time-domain THz waveforms measured from $10$ to $300~\mathrm{K}$ at $-7~\mathrm{T}$ in the easy-plane configuration.
		(b)~Peak-to-peak THz amplitude as a function of temperature in the easy-plane ($-7~\mathrm{T}$, green) and hard-axis ($+7~\mathrm{T}$, orange) configurations.}
	\label{fig:Fig4}
	\subfiglabel{a}{fig:4a}\subfiglabel{b}{fig:4b}
\end{figure}

To examine whether the THz emission extends to room temperature, we measured the waveforms from $10$ to $300~\mathrm{K}$ in an applied magnetic field. In the easy-plane configuration, the main pulse decreases in amplitude with increasing temperature without reversing polarity, while the window echo around $3~\mathrm{ps}$ is almost temperature independent (Fig.~\ref{fig:4a}). In both orientations, the peak-to-peak amplitude declines monotonically, retaining about $24\%$ and $16\%$ of its $10~\mathrm{K}$ value at $300~\mathrm{K}$ with the kagome plane parallel and perpendicular to the $x$-axis field, respectively (Fig.~\ref{fig:4b}). The amplitude drop is smaller than the order-of-magnitude quenching of Lorentz-driven photo-Nernst emission in nonmagnetic heavy metals~\cite{wang2026Pt}. Upon warming, the increased lattice heat capacity and electron--phonon scattering reduce the laser-induced temperature gradient in single-layer metallic films. The intrinsic Berry-curvature ANE in $\mathrm{Mn_3Ga}$ is insensitive to carrier scattering, whereas in heavy metals the shortened carrier relaxation time at higher temperatures strongly suppresses the Lorentz-driven current. Furthermore, the octupole-driven easy-plane response exhibits a clear kink near $190~\mathrm{K}$, above which the signal drops more steeply upon warming, whereas the hard-axis peak-to-peak amplitude decreases almost linearly. The kink corresponds to the composition-dependent magnetoelastic distortion and spin reorientation in hexagonal $\mathrm{Mn_3Ga}$~\cite{Niida1983,Liu2017,Song2026}, which partially suppress the anomalous Nernst transport below $190~\mathrm{K}$ and weaken the easy-plane signal variation at low temperatures.

In summary, we have observed bulk-ANE-driven THz emission from standalone epitaxial $\mathrm{Mn_3Ga}$ films with $(0001)$ kagome planes normal to the substrate. Applying an in-plane magnetic field along the easy plane or the hard $c$ axis at $10~\mathrm{K}$ distinguishes hysteretic octupole switching with zero-field remanent emission from field-linear spin canting. Upon azimuthal sample rotation, the $360^\circ$-periodic zero-field polarization pattern folds into a $180^\circ$ period at $7~\mathrm{T}$ as the easy-plane octupole flips across the hard axis, confirming its octupolar origin. The emission under an applied magnetic field persists up to room temperature. Our findings show single-layer antiferromagnetic THz generation and optical readout of magnetic octupole states.

\begin{acknowledgments}
This work was supported by the National Key Research and Development Program of China (Grants No. 2024YFA1611300, No. 2025YFE0202100 and No. 2022YFA1402600), the Beijing Natural Science Foundation (Grants No. Z230006 and No. IS25044) and the National Natural Science Foundation of China (Grants No. 12574349, No. 12274438 and No. 12504156). This work was supported by the Synergetic Extreme Condition User Facility (SECUF, \url{https://cstr.cn/31123.02.SECUF}).
\end{acknowledgments}

\noindent\textit{Data availability.}---The data that support the findings of this study are available from the corresponding authors upon reasonable request.

\bibliographystyle{apsrev4-2}
\bibliography{MnGa_20261206}

\end{document}